\documentclass[aps,twocolumn,float,floatfix,prx,nofootinbib,superscriptaddress]{revtex4-2} 
\usepackage{graphics,graphicx,epsfig, sidecap} 
\usepackage{amssymb,xcolor} 
\usepackage{epsf,epstopdf,wrapfig} 
\usepackage{amsmath} 
 \usepackage{textgreek,bm,babel}
\usepackage{sidecap} 
\usepackage{bbm}
\usepackage{dsfont}
\usepackage{comment}
\newcommand{\beq}{\begin{equation}} 
\newcommand{\eeq}{\end{equation}} 
\newcommand{\beqn}{\begin{eqnarray}} 
\newcommand{\eeqn}{\end{eqnarray}}

\begin{document} 

\title{Stiffness and sloppiness in simple information theoretic optimization problems}

\author{William Bialek}
\affiliation{Joseph Henry Laboratories of Physics and Lewis--Sigler Institute for Integrative Genomics,   Princeton University, Princeton, NJ 08544 USA} \affiliation{Initiative for the Theoretical Sciences, The CUNY Graduate Center,  365 Fifth Ave, New York NY 10016 USA} 
\author{Stephanie E.~Palmer}
\affiliation{Department of Organismal Biology and Anatomy and Department of Physics, The University of Chicago, Chicago IL 60637 USA}
\affiliation{Center for Computational Neuroscience, Flatiron Institute, 162 5th Ave, New York NY 10010 USA}

\date{\today}

\begin{abstract}
It is an old idea that the brain encodes sensory data to maximize information transmission with limited resources.  Simple examples include  matching the correlations of multidimensional signals or the probability distribution of a single variable to the corresponding structures in the limiting noise source.  These optimization principles have been proposed as schematic theories for spatial receptive fields and color opponency in vision, and for the nonlinear input/output relations of neurons more generally.  We use a combination of numerical and analytic methods to explore the landscape for simple versions of these optimization problems.  Results illustrate three major possibilities:  stiff problems where optimization constrains almost all parameters tightly, true zero modes that arise because of over--parameterization, and sloppy problems where the constraints along different dimensions vary enormously with a nearly scale invariant spectrum.  These results provide a guide to thinking about the interplay of optimality and variability in real brains.
\end{abstract}

\maketitle

\section{Introduction}

Life depends on information  \cite{schrodinger_1944,bialek_12,adami_2024}. To survive  in complex, dynamic environments, organisms need information about the state of these environments, especially information that is relevant to making predictions.  To control their behavior organisms also need information about their internal state, and this is true also for individual cells.  Information is physical, and in living systems it is notable that  resources needed to represent information---molecules, action potentials---are limited.   Not long after Shannon's mathematical formalization of information \cite{shannon_48} it was proposed that substantial parts of neural computation are sculpted by the goal of maximizing information transmission with limited resources \cite{mackay+mcculloch_52,attneave_54,barlow_59}, and more recently this idea has been applied to the representation of information in genetic and biochemical networks \cite{bialek_24,tkacik+tenwolde_2025}.

There are concrete examples where there is direct evidence for the optimization of information flow  \cite{laughlin_1981,brenner+al_2000,fairhall+al_2001,dubuis+al_13,palmer+al_2015,mcgough+al_2024}.\footnote{References in this paragraph are meant to be illustrative and not exhaustive.}  We have more examples in which optimization principles have been applied to models, with varying degrees of realism, to produce semi--quantitative theories for aspects of neural computation \cite{buchsbaum+gottschalk_1983,linsker_1988,atick+redlich_1990,hateren_1992,lewicki_2002,smith+lewicki_2006}.  There are closely related notions of optimization in estimation and discrimination \cite{siebert_1965,siebert_1970,goldstein_1973,bialek_1990,simoncelli_1993, potters+bialek_94,ruyter+bialek_1995,weiss+al_2002,stocker+simoncelli_2006,sinha+al_2021,zhang+stocker_2022}, inference \cite{knill+richards_2011,mao+stocker_2024}, and cue combination \cite{ernst+banks_2002}.  At the same time, there are significant objections to the general applicability of optimization principles.  It is not clear whether the dynamics of evolution, learning, and adaptation are sufficient to find optima in relevant problems.  More subtly, the claim that something is functional or adaptive may be problematic \cite{gould+lewontin_1979}.  Optimization also seems to imply that underlying parameters should be set precisely to particular values \cite{parker+maynardsmith_1990}, yet we see substantial variability, e.g.\ in the number of ion channels or the strength of synapses, even across neurons that are sufficiently similar to be identifiable \cite{prinz+al_2004,marder+goaillard_2006}.

A recent result shows that optimization and variability can coexist \cite{bauer+al_2025}.  This is possible because the landscape for optimization in many problems of relevance to living systems has a spectrum of ``soft modes.'' Concretely, if we look in the neighborhood of the optimum, we can think of curvature in the landscape of performance vs.~parameters as being the stiffness of springs that hold different combinations of parameters to their optimal values (\S\ref{sec:formulation}).  In high dimensional parameter spaces there is a spectrum of stiffnesses (eigenvalues of the Hessian), and in several examples this spectrum is nearly scale invariant.  When this is true, we can have an ensemble of cells or organisms that has a finite entropy per parameter while the mean performance is arbitrarily close to the optimum, and this notion of functional ensembles is more general \cite{taylor+al_2007,demartino+al_2017,demartino+al_2018,mlynarski2021statistical}. Here we explore the landscape in simple information theoretic optimization problems.

The idea of soft modes in parameter space has roots in earlier work by Sethna and colleagues on ``sloppy models'' \cite{transtrum+al_15}. They considered the problem of fitting complex, multi--parameter models to data, and drew attention to the common observation that some combinations of parameters are determined precisely while others are not \cite{brown+sethna_03,gutenkunst+al_07}.  They argued that this defines a broad class of sloppy models \cite{waterfall+al_06,quinn+al_19}   and  opens a path to model simplification \cite{quinn+al_22}; sloppiness also can emerge when we look at coarse--grained data, with connections to the renormalization group \cite{machta+al_2013}.   Here we measure the performance of a system as a channel for transmitting or encoding information, and the  parameters are meant to describe real properties of the underlying biological mechanisms.  In this setting sloppiness does not allow for model simplification but rather points to the ability of the system to achieve essentially optimal performance in many different ways.

We consider two classes of problems.  In the first we imagine multi--dimensional signals and noise drawn from Gaussian distributions and ask how a neural circuit can maximize information transmission by shaping the correlation structure of the signal  to match that of the noise (\S\ref{sec:Copt}).  In the second we consider just a one--dimensional signal but ask how information can be maximized by shaping its distribution  to match that of the noise (\S\ref{sec:Popt}) or using a nonlinear input/output relation  (\S\ref{sec:i/o}).  Solutions to these problems are well known, and provide schematic explanations for center--surround receptive fields and color opponency in vision and the input/output relations of neurons more generally.  What has received far less attention is the landscape for these optimization problems.

Although simple,  these information theoretic problems illustrate all of the major possibilities for the structure of the landscape in the neighborhood of the optimum.  In some problems essentially all   underlying parameters of the system are held near the optimum with springs of nearly equal stiffness, so that pressure for optimal performance suppresses variability.  In other problems reasonable physical descriptions are genuinely over--parameterized, so there are true zero modes along which variability is uninhibited.  Finally there are problems where the spectrum of stiffnesses is nearly scale invariant; we were especially surprised to find that this behavior can be derived exactly from an analytic argument.

Our presentation in \S\S\ref{sec:Copt}--\ref{sec:i/o} focuses on technical matters.  At the end of the paper (\S\ref{sec:implications}) we step back and place our results in a broader context.  While none of these problems captures exactly what real organisms need to do, our results provide a guide for thinking about the interplay of optimality and variability in real brains, removing obstacles to the more general applicability of optimization principles.

\section{Formulation}
\label{sec:formulation}

We will be considering systems that have an input $\bm x$ and an output $\bm y$, and the transformation between these depends on some parameters $\{\theta_{\rm n}\} = \bm \theta$.    In the transformation from input to output, information 
\begin{equation}
I(\bm{\theta}) = I_{\bm{\theta}} (\bm{x}; \bm{y})
\end{equation}
is transmitted.  There is an optimal setting of the parameters $\bm{\theta^*}$ that maximizes the information, and in the examples we study there does not seem to be a problem with multiple local optima.  

We ask about the structure of the landscape in the neighborhood of the optimum,
\begin{equation}
I(\bm{\theta}) = I_{\rm max} - {1\over 2}\sum_{{\rm n,m}=1}^D (\theta_{\rm n} - \theta_{\rm n}^*) H_{\rm nm} (\theta_{\rm m} - \theta_{\rm m}^*)  + \cdots ,
\label{Hdef}
\end{equation}
where $H$ is called the Hessian matrix and the parameter space has $D$ dimensions.  The Hessian is symmetric and we can find eigenvalues $\{\Lambda_\mu\}$ and eigenvectors $\{u_{\rm m}^\mu\}$,
\begin{equation}
\sum_{{\rm m}=1}^D H_{\rm nm}u_{\rm m}^\mu = \Lambda_\mu u_{\rm n}^\mu .
\end{equation}
As usual the eigenvectors form an orthonormal set.
While the different parameters $\{\theta_{\rm n}\}$ interact with one another to determine the information $I_{\bm{\theta}}$,  the parameter combinations
\begin{equation}
\delta\tilde\theta_\mu = \sum_{{\rm n}=1}^Du_{\rm n}^\mu(\theta_{\rm n} - \theta_{\rm n}^*) 
\end{equation}
have, to leading order, independent effects,
\begin{equation}
I(\bm{\theta}) = I_{\rm max} - {1\over 2}\sum_{\mu=1}^D \Lambda_\mu \left(\delta\tilde\theta_\mu\right)^2  + \cdots .
\label{IdiffLambda}
\end{equation}

A useful intuition is that changing parameters costs an ``energy'' $E(\bm{\theta}) =  I_{\rm max} - I(\bm{\theta})$.  In this analogy, the eigenvalues $\Lambda_\mu$ are the stiffnesses of the springs that hold the different parameter combinations near their optimal settings.  If $\Lambda_\mu$ is large then the spring is very stiff and if we want to stay close to optimal performance then we can have only very small parameter variations.  On the other hand, if $\Lambda_\mu$ is small then the spring is floppy and we can have large parameter variations with very little cost.  If we find $\Lambda_\mu = 0$, a true zero mode, this means that the system is genuinely over--parameterized in that some combinations of parameters are (at least to leading order) irrelevant to the functional performance.  In many living systems the dimensionality $D$ of the relevant parameter space can be very large, so it is useful to think about the whole spectrum of eigenvalues $\{\Lambda_\mu\}$ rather than focusing on individual parameters or modes.

\section{Shaping correlations}
\label{sec:Copt}

Imagine a system with $M$ input signals 
\begin{equation}
\bm{x} = \{x_1,\, x_2,\, \cdots ,\, x_M\}
\end{equation}
embedded in a background of noise, so that we observe
\begin{equation}
y_{\rm i} = x_{\rm i} + \eta_{\rm i} .
\end{equation}
For simplicity we assume that both signals and noise are Gaussian, with zero means, so a complete characterization of the underlying probability distributions is given by the covariance matrices
\begin{eqnarray}
\langle x_{\rm i} x_{\rm j}\rangle &=& C_{\rm ij}\\
\langle \eta_{\rm i} \eta_{\rm j}\rangle &=& N_{\rm ij} .
\end{eqnarray}
With these assumptions the joint distribution $P(\bm{x},\bm{y})$ and the two marginal distributions $P(\bm{x})$ and $Q(\bm{y})$ all are Gaussian.
This allows us to  write the information that $\bm{y}$ carries about $\bm{x}$ as\footnote{For convenience in analytic calculations we measure information in nats rather than bits, hence $\ln$ rather than $\log_2$.}
\begin{eqnarray}
I(\bm{x};\bm{y}) &\equiv& \int dx dy\, P(x,y)\ln\left[ \frac{P(x,y)}{P(x)Q(y)}\right]\\
&=& {1\over 2}{\rm Tr}\ln \left( \mathds{1} + \bm{N}^{-1}\bm{C}\right).
\label{ICN}
\end{eqnarray}
How can we shape the correlations of the signal to maximize the information transmission?  We emphasize that the solution to this problem is well known; we give a short derivation to set the stage for our discussion of the landscape for variations around the optimal solution.

If all the signals $x_{\rm i}$ are larger relative to the noise then more information will be transmitted.  To make the problem well posed we constrain the total variance,
\begin{equation}
\sum_{{\rm i}=1}^M \langle x_{\rm i}^2\rangle = {\rm Tr}\,\bm{C} = Ms_0 .
\end{equation}
The constrained optimization problem can then be solved by searching for an extremum of
\begin{equation}
\tilde I = {1\over 2}{\rm Tr}\ln \left( \mathds{1} + \bm{N}^{-1}\bm{C}\right) - \alpha \left( {\rm Tr}\,\bm{C} - Ms_0\right),
\end{equation}
where $\alpha$ is a Lagrange multiplier.  We can see that
\begin{equation}
\frac{\partial\tilde I}{\partial C_{\rm ij}} = {1\over 2} \left[ \left( \mathds{1} + \bm{N}^{-1}\bm{C}\right)^{-1}\bm{N}^{-1}\right]_{\rm ij}   - \alpha \delta_{\rm ij}.
\end{equation}
Then the extremal condition
\begin{eqnarray}
\frac{\partial\tilde I}{\partial C_{\rm ij}}{\bigg |}_{\bm{C} = \bm{C}_{\rm opt}} &=& 0
\label{cond1}\\
\Rightarrow \bm{C}_{\rm opt} + \bm{N} &=& {1\over{2\alpha}}\mathds{1} .
\label{Copt1}
\end{eqnarray}
Thus the optimal structure of the input correlations complements that of the noise so that the output looks ``white,'' i.e. the covariance of $\{y_{\rm i}\}$ is proportional to the unit matrix.

Because the matrix elements $\{C_{\rm ij}\}$ play the role of the parameters $\{\theta_{\rm n}\}$ we have to be a little careful about indices.   
It is useful to write explicitly $\bm{C} = \bm{C}_{\rm opt} +  \bm{\delta C}$, and then the information
\begin{equation}
I(\bm{x};\bm{y})   = {1\over 2}{\rm Tr}\ln \left( \mathds{1} + \bm{N}^{-1}\bm{C}_{\rm opt} + \bm{N}^{-1}\bm{\delta C}\right) .
\end{equation}
But Eq (\ref{Copt1}) implies that $ \mathds{1} + \bm{N}^{-1}\bm{C}_{\rm opt} = (1/2\alpha)\bm{N}^{-1}$, which allows us to write
\begin{eqnarray}
I(\bm{x};\bm{y})  &=& I_{\rm max} +  {1\over 2}{\rm Tr}\ln \left( \mathds{1} + 2\alpha  \bm{\delta C}\right) \\
&=& I_{\rm max} -  \alpha^2 {\rm Tr}  \left(   \bm{\delta C}^2\right) + \cdots\\
&=& I_{\rm max} -  \alpha^2 \sum_{{\rm i,j} =1}^M \left(  \delta C_{\rm ij}\right)^2 + \cdots .
\end{eqnarray}
Comparing with the definition of the Hessian in Eq (\ref{Hdef}) we identify $\theta_{\rm n} = C_{\rm ij}$, but should only allow ${\rm j}\geq {\rm i}$ since $C_{\rm ij}$ is symmetric.  Then for the $M(M-1)/2$ off--diagonal elements we have
\begin{equation}
H_{\rm nm} = 4\alpha^2 \delta_{\rm nm},
\label{HC}
\end{equation}
and for the diagonal terms we have half this value.    Strikingly, Eq (\ref{HC}) tells us that in the problem of choosing correlations to maximize information transmission, most elements of the correlation matrix are held to their optimal values with a ``spring'' of the same stiffness.  

In most cases the organism cannot directly control the correlation structure of the inputs.  An alternative is to imagine the variables $\{y_{\rm i}\}$ as responses to the inputs $\{x_{\rm i}\}$, 
\begin{equation}
y_{\rm i} = \sum_{{\rm j}=1}^M R_{\rm ij} x_{\rm j} + \eta_{\rm i} .
\label{RF1}
\end{equation}
As an example, the signals $\bm{x}$  could be the contrast of an image falling on the photoreceptor cells of the retina and the outputs $\bm{y}$ could be the voltages or spike rates in downstream neurons \cite{atick+redlich_1990,hateren_1992}.  In this picture it is natural to assume that the dominant source of noise is independent and of equal variance in each neuron, so that
\begin{equation}
\langle \eta_{\rm i}\eta_{\rm j}\rangle = \sigma^2\delta_{\rm ij} .
\end{equation}
The analog of Eq (\ref{ICN}) is then
\begin{equation}
I(\bm{x};\bm{y}) = {1\over 2}{\rm Tr}\ln \left( \mathds{1} + {1\over{\sigma^2}}\bm{R}\bm{C}\bm{R^T} \right). 
\label{I_RCR}
\end{equation}
We take the correlations of the inputs $\bm{C}$ to be given, and ask how to adjust the responses $\bm{R}$ to maximize $I(\bm{x};\bm{y})$.

Again we can always transmit more information by making the signals larger, so we need to constrain the magnitude of the responses; we do this by fixing
\begin{equation}
\sum_{{\rm i}=1}^M\langle y_{\rm i}^2\rangle = {\rm Tr}\left( \bm{R C R^T}\right) + M\sigma^2 = M(s_0 +\sigma^2).
\label{fixvar2}
\end{equation}
Thus the optimum response matrix $\bm{R}$ is found by extremizing
\begin{eqnarray}
\tilde I &=& {1\over 2}{\rm Tr}\ln \left( \mathds{1} + {1\over{\sigma^2}}\bm{R}\bm{C}\bm{R^T} \right) \nonumber\\
&&\,\,\,\,\,\,\,\, - \beta\left[ {\rm Tr}\left(\bm{RCR^T}\right) - Ms_0  \right] . 
\end{eqnarray}
The analog of Eqs (\ref{cond1}, \ref{Copt1}) is then
\begin{eqnarray}
\frac{\partial\tilde I}{\partial R_{\rm ij}}{\bigg |}_{\bm{R} = \bm{R}_{\rm opt}} &=& 0\\
\Rightarrow \mathds{1} + {1\over{\sigma^2}} \bm{R}_{\rm opt}\bm{C R^T}_{\rm opt} &\propto& \mathds{1} .
\end{eqnarray}
Thus the optimal response rotates the inputs until they are independent and then rescales so that the variance of the signal in each channel is the same.

Rotating the inputs so that they become independent is familiar as principal components analysis  \cite{shlens_2014}.  Rescaling to equalize variances serves to make optimal use of the ``budget'' for total variances in Eq (\ref{fixvar2}).  But once we have transformed the covariance matrix $\bm{C}$ into something proportional to the unit matrix, this remains true under any further rotation of the coordinate system.  Thus if $\bm{R}_{\rm opt}$ is a response matrix that solves the problem of transmitting information optimally, then so is $\bm{OR}_{\rm opt}$, where $\bm{O}$ is an orthogonal or rotation matrix, such that $\bm{O}^T = \bm{O}^{-1}$.  Perhaps surprisingly, the simple model of linear ``receptive fields''  in Eq (\ref{RF1}) is {\em over-parameterized} for the problem of information transmission.

We note that ``over-parameterized'' is used  loosely in the modern literature, especially since the advent of deep learning.  In some cases it is a qualitative statement that we have built a network which seems to have more parameters than really should be necessary to achieve the desired behavior.  In other cases it means that we have more parameters than examples from which to learn them, so one can change parameters while having no change in the quality of fit to the training data.  Here we mean something stronger.  There is no problem of learning or fitting, since we have taken the signal and noise correlations to be known exactly.  Nonetheless there are directions in parameter space along which we can move while having {\em zero} effect on the objective function.  These changes produce different networks that  convey the same information about the inputs.

A classical example of these ideas is in color vision where we can think of the $\{x_{\rm i}\}$  as the (log) intensities in the three types of human cone, sampled at a single point  \cite{ruderman+al_1998}.
Analysis of hyperspectral measurements on natural scenes shows that the covariance of these signals is
\begin{equation}
\bm{C} =
\left[
\begin{array}{ccc}
 0.0428    &   0.0428   &   0.0395  \\
    0.0428     & 0.0428       & 0.0396  \\
    0.0395      &  0.0396     &   0.0444
\end{array}
\right] ,
\label{C_cone}
\end{equation}
where the cones are in order of long, medium, and short wavelength sensitivity.  The precise equality of several matrix elements seen here is very surprising but comes from the data  \cite{ruderman+al_1998}. One solution to the optimization problem is
\begin{equation}
\bm{R}_{\rm opt}=
\left[
\begin{array}{ccc}
 1.6421  &   1.6437  &  1.6208\\
    5.6552  &   5.3987 & -11.2045\\
   94.2493  & -95.5781    &     1.5186
\end{array}
\right] .
\label{Ropt_color}
\end{equation}
We see that the first channel gives an output proportional to the sum of the inputs in all cones, with (precisely) equal weights, which we call the local ``luminance'' of the image.  The third channel has an output proportional to the difference between the long and medium wavelength cone inputs, or ``red minus green.'' The middle channel corresponds to ``yellow minus blue.''  Thus the principle of optimal information transmission predicts that color signals should be transformed into a (grey level) luminance channel and two color opponent channels \cite{buchsbaum+gottschalk_1983}.  There is overwhelming evidence that the retina transmits information according to this opponent scheme \cite{Gegenfurtner+Kiper_2003}.

What happens if we perturb the response matrix $\bm{R}$?  The argument above predicts that there are three true zero modes, directions in parameter space along which the information does not vary at all.  But if we make random changes to all the elements of $\bm{R}$ then these zero modes effectively are projected out.  Similarly, to obey the variance budget there is one direction in which parameters cannot vary at all.  In total, instead of the nine dimensions corresponding to all the elements of the $3\times 3$ matrix $\bm{R}$, variations are effective in only five dimensions.

\begin{figure}
\includegraphics[width = \linewidth]{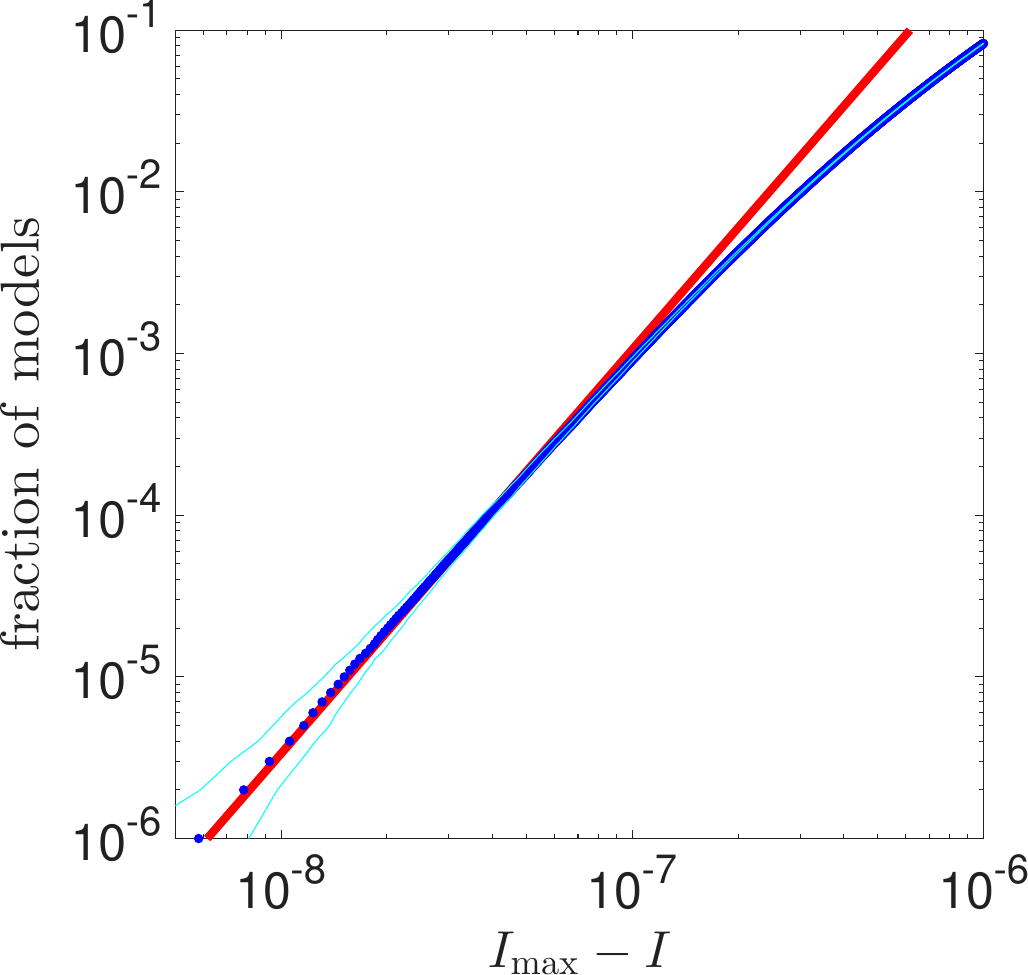}
\caption{Zero modes in color opponency.  We perturb the optimal response matrix in Eq (\ref{Ropt_color}) by adding a Gaussian random matrix with elements that have a standard deviation $\delta R = 0.005$ and compute the information captured about the three cone signals from Eq (\ref{I_RCR}) using the measured covariance matrix in Eq (\ref{C_cone}) and noise $\sigma^2/s_0 = 0.01$.  We do this one million times and plot the fraction of models with information loss less than $I_{\rm max} - I$: mean (blue),  $\pm$ one s.d. across 100 examples of one million matrices (cyan), and  theory from Eq (\ref{scaling}) with $D=5$ (red).  \label{Fig01}}
\end{figure}

To test this prediction of reduction from nine to five dimensions, we make $10^6$ small random perturbations to $\bm{R}$ and count the number of these response matrices that result in information within some distance of the optimum.  If we are effectively in $D$ dimensions then from Eq (\ref{IdiffLambda}) this number of models should scale as 
\begin{equation}
\#\,{\rm of\ models} \propto \left(I_{\rm max} - I\right)^{D/2} ,
\label{scaling}
\end{equation}
for the smallest values of $I_{\rm max} - I$.
This is exactly what we see in Fig \ref{Fig01}, with $D=5$ as predicted.

The variation of color vision across the tree of life has long been a stimulus for the   ``why'' questions that optimization principles aim to answer,\footnote{References once again are illustrative rather than exhaustive.} starting with ideas about the matching of rhodopsin absorption spectra to reflectance spectra in the environment and continuing to a broader view of visual ecology \cite{Barlow_1982,Chittka+Menzel_1992,Osorio+Vorobyev_2005,lind+al_2017,Cronin+al_2014}.  Insects provide a particularly rich set of examples \cite{briscoe+chittka_2001,vanderkooi+al_2021}:  we can trace the genetic basis of spectral tuning in rhodopsins \cite{briscoe2005eyeshine,briscoe2010positive,lienard2021evolution,mcculloch+al_2022}; the molecular mechanisms of pigment choice in individual cells \cite{Wernet+al_2006,Perry+al_2016,mcculloch+al_2022};   the sexual dimorphism in these choices \cite{mcculloch+al_2016,mcculloch+al_2017}; and we find instances of  multiple pigments co--expressed in single cells \cite{Kitamoto+al_1998,Arikawa+al_2003,Mazzoni+al_2008}.  Patterns of co--expression interact with retinal circuitry to enlarge the space of color coding strategies \cite{dang+al_2025}.  Thus while insects use color opponent processing, there is a tremendous variation in the weights with which different signals are combined, especially in butterflies \cite{Belusic+al_2021,Pirih+al_2022}.

There is always the possibility that variations in visual processing strategy across species are driven by variations in the problem being solved, or more generally by the ecological niche in which each species finds itself.  This explanation becomes more challenging as the community discovers more variations across more closely related species that occupy overlapping environments.   There are some suggestions that  coding and processing tasks even in the first stages of insect vision may have multiple solutions that reach the same level of performance \cite{vorobyev+osorio_1998,clark+al_2017}, and our discussion of zero modes makes this idea precise.  Rather than searching for ``explanations'' of variation, we find that even if information flow is optimized there is  no restoring force that opposes variations, at least to leading order.  This happens in an idealized setting where there is a unique visual ecology and a unique well--defined problem that the system is trying to solve, and variations occur along several dimensions.  It is not that something causes variation, but that nothing stops it.

\section{Shaping distributions}
\label{sec:Popt}

In the first problem we considered multidimensional signals drawn from a Gaussian distribution.  Now we consider just a single variable $x$ but allow this variable to have an arbitrary distribution $P(x)$.  Concretely,
\begin{equation}
y = x + \xi ,
\end{equation}
where the noise $\xi$ is Gaussian and $\langle \xi^2\rangle = \sigma^2$; thus
\begin{equation}
P(y|x) = {1\over \sqrt{2\pi\sigma^2}}\exp\left[ - \frac{(y-x)^2}{2\sigma^2}\right] .
\end{equation}
The mutual information can be written as
\begin{equation}
I(x;y) = \int dx\int dy\, P(y| x) P(x) \ln\left[ \frac{P(y|x)}{Q(y)}\right],
\label{Info_IV1}
\end{equation}
where the marginal distribution of outputs
\begin{equation}
Q(y) = \int dx \, P(y| x) P(x) .
\end{equation}
We know that more information will be transmitted if we allow the signal $x$ to be larger when compared with the noise level $\sigma$, so to set a scale we choose the mean $\langle x\rangle = 0$  and the variance $\langle x^2 \rangle = 1$.  

The assumption of Gaussian noise, with variance $\sigma^2$ independent of $x$, allows us to rewrite the information   as
\begin{equation}
I(y;x) = -\int dy\, Q(y)\ln Q(y) - {1\over 2}\ln(2\pi e\sigma^2) .
\label{Info_IV2}
\end{equation}
Thus maximizing the information is equivalent to maximizing the entropy of the distribution of outputs.  Since we have a constraint on the variance, this maximum is achieved when $Q(y)$ is Gaussian, which (again, with Gaussian noise) means that $P(x)$ should be Gaussian.  The result is
\begin{eqnarray}
P_{\rm opt} (x) &=& {1\over\sqrt{2\pi}}e^{-x^2 /2}\\
Q_{\rm opt} (y) &=& {1\over\sqrt{2\pi(1+\sigma^2)}}e^{-y^2 /2(1+\sigma^2)}\\
I_{\rm max} &=& {1\over 2}\ln\left( 1 + {1\over{\sigma^2}}\right) .
\end{eqnarray}
As in \S\ref{sec:Copt}, this result for the optimum is well known \cite{Cover+Thomas_1991}.

To examine the landscape in the neighborhood of optimality we write
\begin{equation}
P(x) = P_{\rm opt}(x) + \phi(x) P_{\rm opt}(x)
\label{dP1}
\end{equation}
and expand the information $I(x;y)$ to leading order in $\phi(x)$.  Because we are allowing for distributions of arbitrary shape, there are formally infinitely many parameters, and the function $\phi(x)$ plays the role of $\bm{\delta\theta}$.  We choose to define $\phi(x)$ as a fractional change in the distribution so that it is dimensionless.  A different version of this problem was addressed by Abbe and Zheng \cite{abbe+zheng_2012}, with similar results to those given here.

When we change the distribution of inputs as in Eq (\ref{dP1}) the distribution of outputs also changes,
\begin{eqnarray}
Q(y) &=& Q_{\rm opt}(y) + \Delta Q(y)\\
\Delta Q(y) &=& \int {{dx}\over\sqrt{2\pi\sigma^2}} \phi(x) P_{\rm opt} (x) e^{-(y-x)^2/2\sigma^2} .
\end{eqnarray}
But from Eq (\ref{Info_IV2}) we can see that
\begin{equation}
I(x;y)  = I_{\rm max} -  {1\over 2}\int {{dy}\over{Q_{\rm opt}(y)}} [\Delta Q(y) ]^2 + \cdots .
\end{equation}
Substituting, we can write this as
\begin{equation}
I(x;y)  = I_{\rm max} -  {1\over 2}\int dx dx' \,\phi(x) K(x, x') \phi(x') + \cdots ,
\label{K1}
\end{equation}
where now the kernel or integral operator $K(x,x')$ plays the role of the Hessian.  Explicitly, 
\begin{eqnarray}
K(x,x') &\propto&  \exp\left[ - {{1+\sigma^2}\over{2\sigma^2}}F(x,x')\right] ,\\
F(x,x') &=&   x^2 + (x')^2 - {{(x + x')^2}\over{2+\sigma^2}} .
\end{eqnarray}
Note that since we are interested in the variation of eigenvalues with rank, we can ignore constant prefactors in the definition of the operator $K$.

\begin{figure}[b]
\centerline{\includegraphics[width = \linewidth]{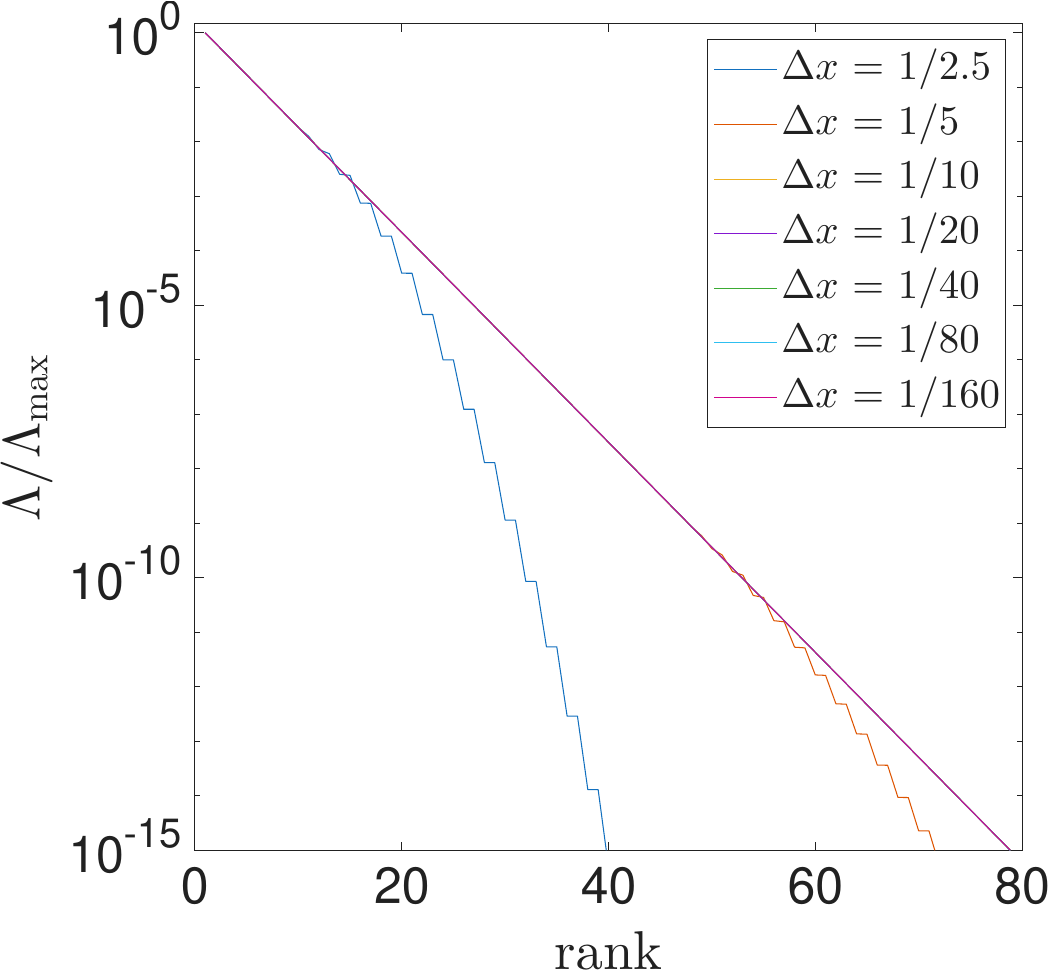}}
\caption{Ranked eigenvalues of the matrix $\tilde K$ from Eq~(\ref{tildeK}).  Results are shown for different lattice spacings in the discretization of the axis $-10 < x < 10$ and eigenvalues are normalized by their maxima. The noise level is $\sigma^2 = 0.1$. \label{Fig02}}
\end{figure}

We want to find the eigenvalues and eigenfunctions
\begin{equation}
\int dx'\,K(x,x')\phi_\mu(x') = \Lambda_\mu \phi_\mu(x) .
\label{Keig}
\end{equation}
To do this numerically we discretize the $x$ axis, with
\begin{equation}
x_n = n\Delta x
\end{equation}
and $n$ is an integer with $-10/\Delta x \leq n \leq10/\Delta x$ so we cover the range $-10\leq x \leq 10$.
Then we have
\begin{equation} 
 \sum_m \Delta x K(x_n,x_m ) \phi_\mu(x_m) = \Lambda_\mu \phi_\mu(x_n) ,
 \label{phi_def}
\end{equation}
and hence we can treat
\begin{equation}
\tilde K_{nm} = \Delta x K(x_n,x_m )
\label{tildeK}
\end{equation}
as a simple matrix to be diagonalized.  The sanity check is that the answer should stabilize at small $\Delta x$.
Results are shown in Fig \ref{Fig02} at $\sigma^2 = 0.1$.

We see that once $\Delta x \lesssim 0.1$, the results stabilize over almost the full dynamic range.  The eigenvalues are spread over more than fifteen decades, and across this full dynamic range the spectrum is exactly exponential.\footnote{Strictly speaking our analysis here allows perturbations $\phi(x)$ that spoil the normalization of $P$ or violate the constraint $\langle x^2 \rangle = 1$.  This means that the Hessian we compute has two extra modes which we should project out.    This changes the behavior at low rank but leaves the exponential tail unperturbed, as discussed in a closely related problem \cite{abbe+zheng_2012}.}  This is the signature of ``sloppiness'' identified by Sethna and colleagues in the fitting of complex, multi--parameter models to data \cite{transtrum+al_15,brown+sethna_03,gutenkunst+al_07,waterfall+al_06,machta+al_2013,quinn+al_19,quinn+al_22}.

\begin{figure}[t]
\includegraphics[width = \linewidth]{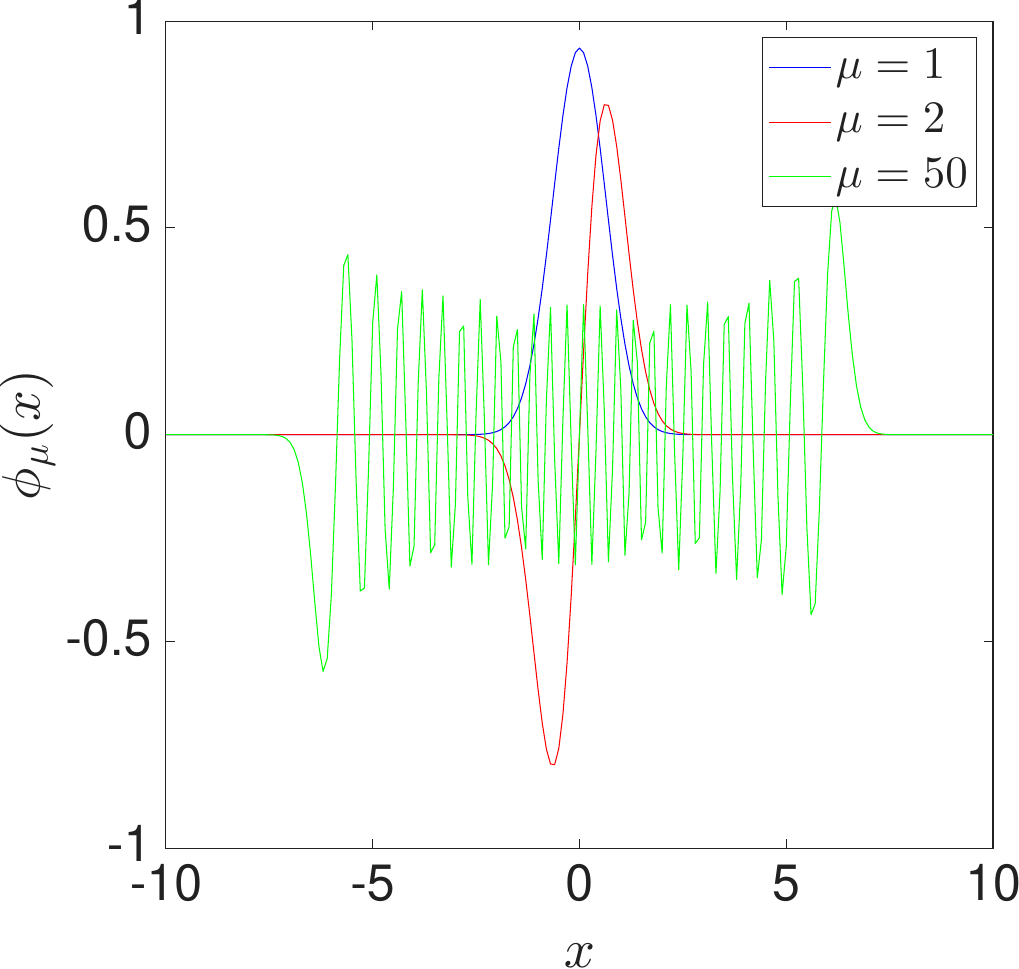}
\caption{Examples of the eigenfunctions $\phi_\mu(x)$ from Eqs~(\ref{phi_def}) and (\ref{phinorm}), with lattice spacing $\Delta x = 0.1$. \label{Fig03}}
\end{figure}

Figure \ref{Fig03} shows examples of the eigenfunctions $\phi_\mu (x)$, with normalization
\begin{equation}
\int dx\, \phi_\mu^2(x) = \Delta x \sum_n \phi_\mu^2(x_n) = 1.
\label{phinorm}
\end{equation}
As might be expected, the largest eigenvalues are associated with smooth bumps localized in the center of the distribution $P_{\rm opt}(x)$.  In contrast, smaller eigenvalues correspond to rapidly varying eigenfunctions that extend further into the tail of the distribution.

The precision of the exponential spectrum in Fig \ref{Fig02} makes us wonder if this might be an exact result.  In fact this can be shown analytically.  The outline of the argument is familiar from problems such as the quantum harmonic oscillator \cite{schiff_1949}.
 First, the Gaussian form of the kernel $K(x,x')$ motivates an ansatz for the eigenfunctions
\begin{equation}
\phi_\mu (x) = e^{-Ax^2/2}  \sum_n a_n x^n .
\end{equation}
This guess solves Eq~(\ref{Keig}) if we choose $A$ correctly as a function of $\sigma$, and then we obtain a recursion relation for the coefficients $\{a_n\}$.  In order to be sure that the eigenfunctions are bounded the series must terminate, and this fixes the eigenvalues.  The eigenfunction with $a_n =0$ for $n\geq\mu$ then has 
\begin{equation}
\Lambda_\mu \propto \exp\left[ -\gamma(\sigma) \mu\right] ,
\label{expdecay}
\end{equation}
where, as with the coefficient $A$, the exponential slope $\gamma$  depends on the noise level $\sigma$.

These analytic results show that the spectrum of eigenvalues should be exactly exponential, and the eigenfunctions associated with progressively smaller eigenvalues correspond to perturbations of the probability distribution that are modulated by higher and higher order polynomials.  These results are consistent with the numerics in Figs \ref{Fig02} and \ref{Fig03}.  Although the exponential eigenvalue spectrum appears in many contexts, this may be the simplest case in which it has been derived exactly.

When the dimensionality of parameter space is high, it is useful to think not about the discrete sequence of Hessian eigenvalues but about an eigenvalue density:
\begin{equation}
\rho(\lambda) \equiv \sum_{\mu =1}^D \delta( \lambda -\Lambda_\mu) \rightarrow \int_1^D d\mu\, \delta( \lambda -\Lambda_\mu).
\end{equation}
With the exponential decay of eigenvalues as in Eq~(\ref{expdecay}), we find $\rho(\lambda) \propto 1/\lambda$, so that this density is scale invariant.

\section{Input/output relations}
\label{sec:i/o}

In most contexts the organism is not able to choose the distribution of inputs.  But what neurons---and signaling mechanisms more generally---can do is to pass input signals through a nonlinearity that reshapes the input distribution.  The simplest version of this problem is
\begin{equation}
y = g(x) + \eta ,
\end{equation}
where again $\eta$ is Gaussian noise with variance $\sigma^2$.  To set a scale we constrain $1 \geq g(x) > 0$, and now we ask for the input/output relation that maximizes the information $I(x;y)$.   In the low noise limit this is the problem that was solved by Laughlin \cite{laughlin_1981}, who argued that this optimization correctly predicted the input/output relation of second order neurons in the fly's visual system.  

We will work in the same low noise limit, where optimality corresponds to ``histogram equalization,'' or a uniform $Q_{\rm opt}(y) = 1$ on the interval $1\geq y > 0$.   To achieve this, the mean input/output relation must obey
\begin{equation}
  {{dg_{\rm opt}(x)}\over{dx}} = \pm P(x),
\end{equation}
with one global choice of sign corresponding to excitatory or inhibitory responses. We look near the optimum,
\begin{equation}
g(x) = g_{\rm opt} (x) + \Delta g(x),
\label{deltag}
\end{equation}
to give,  in parallel with Eq~(\ref{K1}),
\begin{equation}
I(x;y)  = I_{\rm max} -  {1\over 2}\int dx dx' \,\Delta g(x) K_2(x, x') \Delta g(x')+ \cdots ,
\label{K2}
\end{equation}
and then examine the spectrum of the Hessian operator $K_2(x,x')$.
We write the information as in Eq (\ref{Info_IV2}), with
\begin{equation}
Q(y) = {1\over\sqrt{2\pi\sigma^2}} \int dx\, P(x) \exp\left[ -\frac{(y - g(x))^2}{2\sigma^2}\right ].
\end{equation}
Using Eq~(\ref{deltag}) we can expand   in $\Delta g(x)$ to identify
\begin{eqnarray}
 K_2(x,x')  &\propto& P(x) P(x')\int {{dy}\over {Q_{\rm opt}(y)}} f(y,x) f(y,x') , \nonumber\\
 &&\\
 f(y,x) &=& [g_{\rm opt}(x) - y] \exp\left[ -\frac{(y - g_{\rm opt}(x))^2}{2\sigma^2}\right ] .\nonumber\\
 &&
\end{eqnarray}
This looks complicated but can be simplified in the low noise limit.  First, we have $Q_{\rm opt}(y) = 1$.  Second, although $y$ should be limited to the unit interval, for small $\sigma^2$ the Gaussian terms fall away quickly enough that we can extend the limits of integration to $\pm\infty$ and perform the Gaussian integrals exactly.  Finally we can change variables from $x$ to $z = g_{\rm opt}(x)$ and define
\begin{equation}
\psi(z) = \Delta g(x){\bigg |}_{x = g_{\rm opt}^{-1}(z)} .
\end{equation}
The result is that
\begin{eqnarray}
I(x;y)  &=& I_{\rm max} -  {1\over 2}\int dz dz' \,\psi(z) G(z, z') \psi(z')\nonumber\\
&& \,\,\,\,\,\,\,\,\,\,\,\,\,\,\,\,\,\,\,\, + \cdots ,\label{G2a}\\
G(z,z') &\propto& \left[ 2\sigma^2 - (z-z')^2  \right]
e^{ - \left( z-z'\right)^2/4\sigma^2}.
\label{G2b}
\end{eqnarray}
As before we are interested in the variation of eigenvalues with their rank, and so can ignore constant prefactors. In this low noise limit the actual distribution of inputs $P(x)$ drops out of the calculation and the Hessian spectrum becomes universal once we transform to $\psi(z)$ from the original $\Delta g(x)$.

\begin{figure} [t]
\includegraphics[width = \linewidth]{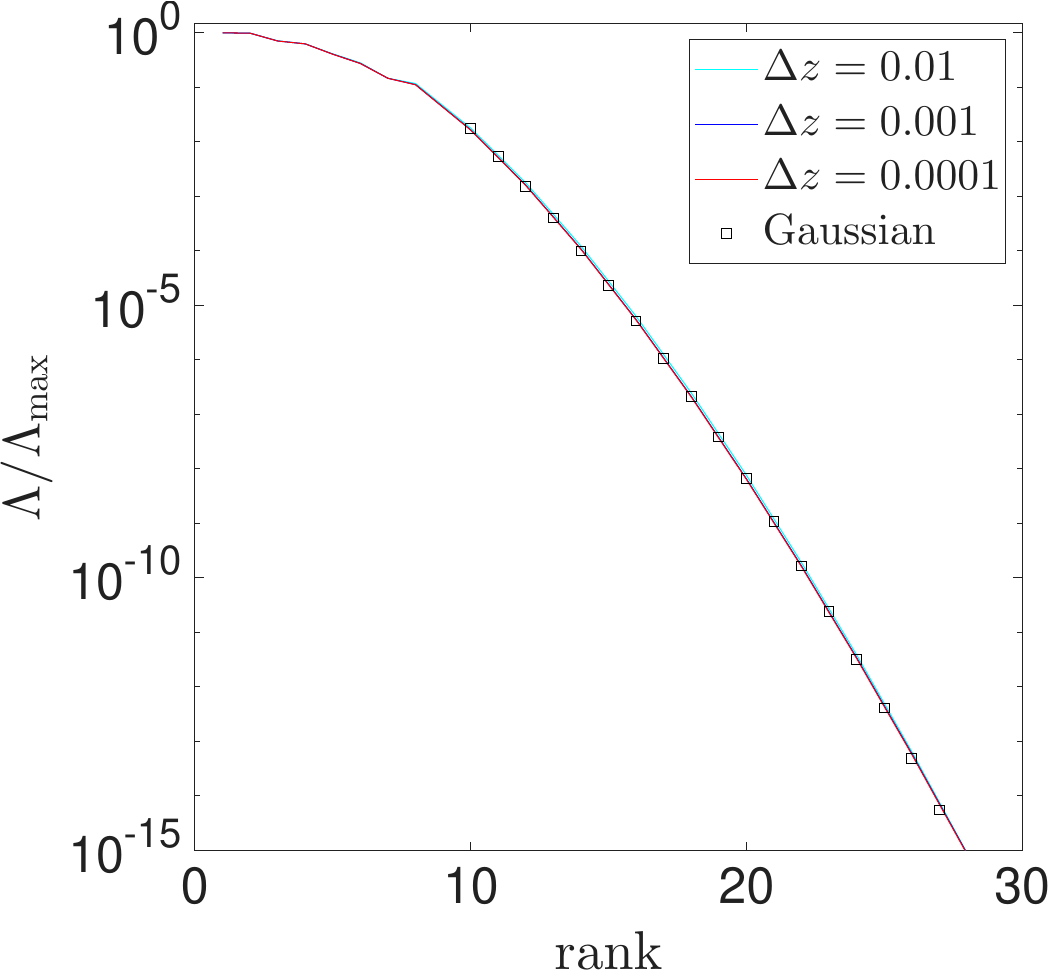}
\caption{Eigenvalues of $\tilde G$ from Eq~(\ref{tildeG}).   Results are shown for different lattice spacings in the discretization of the axis $0 < z < 1$, and eigenvalues are normalized by their maxima.  A fitted Gaussian decay provides a comparison to guide the eye. The noise level $\sigma = 0.1$.
\label{G2fig}}
\end{figure}

We notice that $G(z,z')$ is a function only of $z-z'$, as expected if there were translation invariance along the $z$ axis.  This is not quite right because $z$ is bounded and the edges spoil the invariance.  We expect that this effect is small when $\sigma \ll 1$, and if we ignore it then the eigenvalues of $G$ can be found by Fourier transforming; this predicts that the decay of the eigenvalues will be dominated by a Gaussian function of their rank.  We can check this by discretizing the $z$ axis in steps of size $\Delta z$ and
diagonalizing the matrix
\begin{equation}
\tilde G_{nm} = \Delta z G (z_n, z_m)
\label{tildeG}
\end{equation}
numerically in the finite interval $0 < n < 1/\Delta z$, parallel to the analysis of $\tilde K$ in Fig~\ref{Fig02}.  Results are shown in Fig~\ref{G2fig}, demonstrating that results are stable as we make the discretization at higher and higher resolution.  In addition we see an approximately Gaussian decay even though the boundaries at $z=0,1$ have a substantial quantitative effect.  Again we emphasize that all of this analysis is at small noise levels, to connect with the original argument by Laughlin \cite{laughlin_1981}.

To summarize, the problem of matching the distribution of inputs to a system with Gaussian noise, maximizing information transmission, defines a landscape in which the spectrum of Hessian eigenvalues has an exactly exponential decay.  If we fix the input distribution and instead optimize a nonlinear input/output relation with the same goal, the Hessian spectrum is ``super sloppy'' with an approximately Gaussian rather than exponential decay.    

\section{Implications}
\label{sec:implications}

Optimization is at once an appealing and a controversial idea.  Some find it obvious that living systems should perform near their physical limits since evolution has had more than a billion years to tune the underlying parameters.  Others find it ridiculous, since realistic evolutionary dynamics are not guaranteed to optimize anything, especially in changing environments.  We emphasize that optimization is an experimental question:  do particular systems actually come close to optimizing some well defined objective?    The answer in some cases is yes, unambiguously.  What is not clear is whether these examples are the prototypes or the exceptions.

As emphasized by Parker and Maynard Smith \cite{parker+maynardsmith_1990}, if we think that optimization is a useful idea then we need to explain the observed levels of variability, and these observations have been sharpened by our ability to measure parameters such as protein copy numbers in single cells or the strengths of individual synapses \cite{marder+goaillard_2006}.  There is a widely shared intuition that variability and optimality are in opposition, but this depends on the landscape for optimization.

We can imagine several possibilities.  In one limit, near optimal performance requires all parameters to be tuned very precisely, as if they were held to their ideal settings by very stiff springs.   In this case the observation of variability really would be direct evidence against optimality.  At the opposite extreme are true zero modes, where there are combinations of parameters that can be changed with genuinely zero effect on the performance of the system.  We can think of this as generalizing the notion of neutrality in evolutionary dynamics \cite{Kimura_1968,King+Jukes_1969,Kimura_1983}. More generally we expect to see a spectrum of parameter sensitivities, but the surprise is that in some cases this spectrum can be essentially scale invariant or ``sloppy.'' 

Simple information theoretic optimization principles have been proposed as paths to understanding the responses of neurons early in sensory processing pathways \cite{laughlin_1981,buchsbaum+gottschalk_1983,linsker_1988,atick+redlich_1990,hateren_1992,lewicki_2002,smith+lewicki_2006}, building on classical ideas \cite{attneave_54,barlow_59}.  While the solutions to these problems are well known, less attention has been paid to the landscape for optimization, and this is what we have explored here.  These simple problems exhibit all of the possibilities enumerated above:  stiffness, zero modes, and sloppiness. The problems are simple enough that we have analytic results in agreement with numerical experiments.

Characterizing the landscape for optimization invites us to go beyond the optimal setting of parameters to think about a {\em distribution} of parameters $P({\bm\theta})$ that, on average, delivers something very close to optimal performance \cite{bauer+al_2025,taylor+al_2007,demartino+al_2017,demartino+al_2018,mlynarski2021statistical}.  If we are focused on the information transmission $I({\bm\theta} )$ then we want cells, circuits, or organisms drawn out of this distribution to achieve an average 
\begin{equation}
{\bar I} = \int d^D\theta\, P({\bm\theta})I({\bm\theta} ) .
\end{equation}
It makes sense to ask that there be no other constraints, so that this distribution should generate parameters that are as variable as possible consistent with $\bar I$.  This maximally variable, or maximum entropy distribution \cite{jaynes_57} is mathematically equivalent to a Boltzmann distribution in which the (negative) information plays the role of an effective energy $E_{\rm eff}({\bm\theta}) $,
\begin{eqnarray}
P({\bm\theta}) &=& {1\over Z} e^{-E_{\rm eff}({\bm\theta})/T},\\
E_{\rm eff}({\bm\theta}) &=& - I({\bm\theta} ),
\end{eqnarray}
and the effective temperature $T$ is chosen to give the correct value of $\bar I$.  Near the optimum ${\bm \theta}^*$, if we substitute from Eq~(\ref{IdiffLambda}) we see that the eigenvalues $\Lambda_\mu$ are exactly the stiffnesses of springs in the energy function $E_{\rm eff}({\bm\theta})$ \cite{bauer+al_2025}.  This allows us to make several predictions.

In systems with true zero modes, we can have finite variations in parameters with (to leading order) zero reduction in information transmission.  Optimization thus does {\em not} predict, for example, a single ideal receptive field or pattern of color opponency in the retina (\S\ref{sec:Copt}) but rather a whole manifold of solutions.  We should find these different solutions implemented at different points in the retina of a single individual, at corresponding points in the retinas of different individuals, and in the variations across closely related species.  Although we should remember that we have been solving very simplified problems, it seems significant that such variations are observed in the natural world.  Instead of squeezing these variations into limited categories, or searching for what drives these variations, we should try to connect their full distribution to the underlying landscape.

In systems with sloppy or soft modes, we can have an extensive entropy in parameter space with an arbitrarily small reduction in information transmission \cite{bauer+al_2025}.  Optimization thus does {\em not} predict, for example, a single ideal input/output relation for neurons but rather a spectrum of variations around some ideal, and  these variations need not be low--dimensional (\S\ref{sec:i/o}).  Instead of fitting input/output relations to limited parametric forms, we should try to characterize the distribution of these relations in a high--dimensional function space.

Our results on the landscape for optimization of information transmission emphasize the need to describe the  distribution of coding strategies used by brains, even as they solve the same problem.  Variability is not evidence against optimality.  Indeed, in the absence of any other constraints we expect to see substantial variations.  Rather than being ``biological noise,'' the structure of these variations should provide decisive tests for theory.

\newpage

\begin{acknowledgments}
The authors used Claude (Opus 5.6, Anthropic) to proofread a near-final version of the manuscript, to check derivations and numerical results, and to search for and verify references. The authors wrote the text, reviewed all suggestions, and take full responsibility for the content. This work was supported in part by a Polymath Award from Schmidt Sciences to SEP, by National Science Foundation Grant PHY--2514941 to WB, and  by a Simons Senior Fellowship to WB. SEP thanks the Center for Computational Neuroscience at the Flatiron Institute for its hospitality while part of this work was carried out. The Flatiron Institute is a division of the Simons Foundation. 
\end{acknowledgments}

\bibliography{opt+var_2}

@article{mlynarski2021statistical,
  title={Statistical analysis and optimality of neural systems},
  author={M{\l}ynarski, Wiktor and Hled{\'\i}k, Michal and Sokolowski, Thomas R and Tka{\v{c}}ik, Ga{\v{s}}per},
  journal={Neuron},
  volume={109},
  number={7},
  pages={1227--1241},
  year={2021},
  publisher={Elsevier}
}

@article{laughlin_1981,
author = {S B Laughlin}, 
title = {A simple coding procedure enhances a neuron's information capacity},
journal =  {Zeitschrift f\"ur Naturforschung},
volume =  {36c},
pages =  {910--912},
year =  {1981}
}

@article{brenner+al_2000,
title = {Adaptive rescaling maximizes information transmission},
author = {N Brenner and W Bialek and R de Ruyter van Steveninck}, 
journal = {Neuron},
volume = { 26},
pages = {695--702},
year = {2000}
}

@article{fairhall+al_2001,
title = {Efficiency and ambiguity in an adaptive neural code},
author = {A L Fairhall and G D Lewen and W Bialek and R R de Ruyter van  Steveninck}, 
journal = {Nature},
volume =   {412},
pages = {787--792},
year = {2001}
}

@inproceedings{linsker_1988,
 author = {Linsker, Ralph},
 booktitle = {Advances in Neural Information Processing Systems},
 editor = {D. Touretzky},
 pages = {186--194},
 publisher = {Morgan-Kaufmann},
 address = {San Francisco},
 title = {An application of the principle of maximum information preservation to linear systems},
  volume = {1},
 year = {1988}
}

@book{bialek_12,
  author = {W. Bialek},
  year = {2012},
  title = {Biophysics: Searching for Principles},
  address = {Princeton NJ},
  publisher = {Princeton University Press},
}

@book{schrodinger_1944,
author = {Erwin Schr\"odinger},
title = {What Is Life? The Physical Aspect of the Living Cell},
publisher = {Cambridge University Press},
address = {Cambridge UK},
year = {1944}
}

@incollection{bialek_24,
  author = {W. Bialek},
  year = {2024},
  title = {Ambitions for theory in the physics of life},
  booktitle = {Les Houches Summer School Lecture Notes},
  booksubtitle = {Theoretical Biological Physics 2023},
  editor = {A.--F. Bitbol and T. Mora and I. Nemenman and A. M. Walczak},
  publisher = {SciPost Physics Lecture Notes 84},
}

@article{tkacik+tenwolde_2025,
author = {G Tka\v{c}ik and P R ten~Wolde}, 
title = {Information processing in biochemical networks},
journal = {Annual Review of Biophysics},
volume = {54},
pages =  {249--274},
year = {2025}
}

@article{transtrum+al_15,
  author = {M. K. Transtrum and B. B. Machta and K. S. Brown and B. C. Daniels and C. R. Myers and J. P. Sethna},
  year = {2015},
  title = {Perspective: Sloppiness and emergent theories in physics, biology, and beyond},
  journal = {Journal of Chemical Physics},
  volume = {143},
  pages = {010901},
}

@article{brown+sethna_03,
  author = {K. S. Brown and J. P. Sethna},
  year = {2003},
  title = {Statistical mechanical approaches to models with many poorly known parameters},
  journal = {Physical Review E},
  volume = {68},
  pages = {021904},
}

@article{gutenkunst+al_07,
  author = {R. N. Gutenkunst and J. J. Waterfall and F. P. Casey and K. S. Brown and C. R. Myers and J. P. Sethna},
  year = {2007},
  title = {Universally sloppy parameter sensitivities in systems biology models},
  journal = {PLoS Computational Biology},
  volume = {3},
  pages = {e189},
}

@article{waterfall+al_06,
  author = {J. J. Waterfall and F. P. Casey and R. N. Gutenkunst and K. S. Brown and C. R. Myers and P. W. Brouwer and V. Elser and J. P. Sethna},
  year = {2006},
  title = {Sloppy--model universality class and the {V}andermonde matrix},
  journal = {Physical Review Letters},
  volume = {97},
  pages = {150601},
}

@article{machta+al_2013,
title = {Parameter space compression underlies emergent theories and predictive models},
author = {B B Machta and R Chachra and M K Transtrum and J P Sethna},
journal = {Science},
volume = {342},
pages = {604-607},
year = {2013}
}

@article{quinn+al_19,
  author = {K. N. Quinn and H. Wilber and A. Townsend and J. P. Sethna},
  year = {2019},
  title = {Chebyshev approximation and the global geometry of model predictions},
  journal = {Physical Review Letters},
  volume = {122},
  pages = {158302},
}

@article{quinn+al_22,
  author = {K. N. Quinn and M. C. Abbott and M. K. Transtrum and B. B. Machta and J. P. Sethna},
  year = {2022},
  title = {Information geometry for multiparameter models: New perspectives on the origin of simplicity},
  journal = {Reports on Progress in Physics},
  volume = {86},
  pages = {035901},
}

@article{ruderman+al_1998,
author = {D. L. Ruderman and T. W. Cronin and C.--C. Chiao},
title = {Statistics of cone responses to natural images: Implications for visual coding},
journal = {Journal of the Optical Society of America A},
volume = {15},
pages = {2036--2045},
year = {1998}
}

@article{dubuis+al_13,
  author = {J. O. Dubuis and G. Tka\v{c}ik and E. F. Wieschaus and T. Gregor and W. Bialek},
  year = {2013},
  title = {Positional information, in bits},
  journal = {Proceedings of the National Academy of Sciences (USA)},
  volume = {110},
  pages = {16301-16308},
}

@article{mcgough+al_2024,
    author = {McGough, L and Casademunt, H  and Nikoli\' c, M and Aridor, Zoe and Petkova, M D and  Gregor, T and Bialek, W},
    title = {Finding the last bits of positional information},
    journal = {PRX Life},
volume = {2},
pages = {013016},
    year = {2024}
}

@article{atick+redlich_1990,
author = {J J Atick and A N Redlich}, 
title = {Towards a theory of early visual processing},
journal =  {Neural Computation},
volume =  {2},
pages =  {308--320},
year =  {1990}
}

@book{schiff_1949,
author = {L. I. Schiff},
title = {Quantum Mechanics},
publisher = {McGraw--Hill},
address = {New York},
year = {1949}
}

@article{hateren_1992,
author = {J H van~Hateren}, 
title = {Real and optimal neural images in early vision},
journal =   {Nature},
volume =  {360},
pages = {68--70},
year = {1992}
}

@article{buchsbaum+gottschalk_1983,
author = {G Buchsbaum and A Gottschalk}, 
title = {Trichromacy, opponent colours coding and optimum colour information transmission in the retina},
journal =  {Proceedings of the  Royal  Society of London B},
volume =  {220},
pages = {89--113},
year = {1983}
}

@article{Gegenfurtner+Kiper_2003,
author = {Karl R Gegenfurtner and Daniel C Kiper},
title = {Color vision},
journal = {Annual Review of Neuroscience},
volume = {26},
pages = {181--206},
year = {2003}
}

@article{lewicki_2002,
author = {Michael S Lewicki},
title = {Efficient coding of natural sounds},
journal = {Nature Neuroscience},
volume = {5},
pages ={356--363},
year = {2002}
}

@article{smith+lewicki_2006,
title = {Efficient auditory coding},
author = {Evan C Smith and Michael S Lewicki},
journal = {Nature},
volume = {439}, 
pages = {978--982},
year = {2006}
}

@book{adami_2024,
author = {Christoph Adami},
title = {The Evolution of Biological Information: How Evolution Creates Complexity, from Viruses to Brains},
publisher =  {Princeton University Press},
address = {Princeton NJ},
year = {2024}
}

@article{potters+bialek_94,
author = {M Potters and  W Bialek},  
title = {Statistical mechanics and visual signal processing},
journal =  {Journal de Physique I France},
volume = {4}, 
pages = {1755--1775},
year = {1994}
}

@article{ernst+banks_2002,
title = {{Humans integrate visual and haptic information in a statistically optimal fashion}},
author = {M O Ernst and M S Banks},
journal = {Nature},
volume  =  {415},
pages = {429--433},
year = {2002}
}

@misc{bauer+al_2025,
title = {Optimization and variability can coexist},
author = {M Bauer and W Bialek and  C W Goddard and C M Holmes and K Krishnamurthy and  S E Palmer and  R Pang and  D J Schwab  and L Susman},
eprint = {arXiv:2505.23398 [q--bio.QM]},
year = {2025}
}

@misc{shlens_2014,
author = {J Shlens},
title = {A tutorial on principal component analysis},
eprint = {arXiv:1404.1100 [cs.LG]},
year = {2014}
}

@misc{taylor+al_2007,
title = {Information and fitness},
author =  {Taylor, Samuel F and Tishby, Naftali and Bialek, William},
eprint = {arXiv:0712.4382 [q--bio.PE]},
year = {2007}
}

@article{Kimura_1968,
author = {Motoo Kimura},
title = {Evolutionary Rate at the Molecular Level},
journal = {Nature},
volume = {217},
pages = {624--626},
year =  {1968}
}

@article{King+Jukes_1969,
author = {Jack Lester King and Thomas Jukes},
title = {Non--{D}arwinian evolution},
journal = {Science},
volume = {164},
pages = {788-798},
year = {1969}
}

@book{Kimura_1983,
author = {Motoo Kimura},
title = {The Neutral Theory of Molecular Evolution},
year = {1983},
publisher = {Cambridge University Press}, 
address = {Cambridge UK}
}

@article{shannon_48,
  author = {C. E. Shannon},
  year = {1948},
  title = {A mathematical theory of communication},
  journal = {Bell System Technical Journal},
  volume = {27},
  pages = {379--423 \& 623--656},
}

@article{jaynes_57,
  author = {E. T. Jaynes},
  year = {1957},
  title = {Information theory and statistical mechanics},
  journal = {Physical Review},
  volume = {106},
  pages = {620-630},
}

@article{demartino+al_2017,
title = {Quantifying the entropic cost of cellular growth control},
author = {De Martino,Daniele and  Capuani, Fabrizio and De Martino, Andrea},
journal = {Physical Review E},
volume = {96},
pages = {010401},
year = {2017}
}

@article{demartino+al_2018,
title = {Statistical mechanics for metabolic networks during steady state growth},
author = {De Martino, Daniele and Andersson, Anna MC and Bergmiller, Tobias and Guet, C\v{a}lin C.  and  Tka\v{c}ik, Ga\v{s}per},
journal = {Nature Communications},
volume = {9},
pages = {2988},
year = {2018}
}

@article{mackay+mcculloch_52,
author = {D MacKay and W S McCulloch}, 
title = {The limiting information capacity of a neuronal link},
journal =  {Bulletin of Mathematical Biophysics},
volume = {14},
pages = {127--135},
year = {1952}
}

@article{attneave_54,
author = {F Attneave},  
title = {Some informational aspects of visual perception},
journal =   {Psychological Review},
volume =  {61},
pages = {183--193},
year = {1954}
}

@incollection{barlow_59,
author = {H B Barlow}, 
title = {Sensory mechanisms, the reduction of redundancy, and intelligence},
booktitle = {Proceedings of the Symposium on the Mechanization of Thought Processes, volume 2}, 
editors = {D V Blake and A M Uttley}, 
pages = {537--574},
publisher = {HM Stationery Office}, 
address = {London}, 
year = {1959}
}

@article{gould+lewontin_1979,
author = {S J Gould and R C Lewontin}, 
title ={{The spandrels of San Marco and the Panglossian paradigm: A critique of the adaptationist programme}},
journal =  {Proceedings of the Royal Society of London B},
volume =  {205},
pages = {581--598},
year = {1979}
}

@article{prinz+al_2004,
author = {A A Prinz and  D Bucher and E Marder}, 
title = {Similar network activity from disparate circuit parameters},
journal =  {Nature Neuroscience},
volume = {7},
pages = {1345--1352},
year = {2004}
}

@article{marder+goaillard_2006,
author = {E Marder and J M Goaillard}, 
title = {Variability, compensation and homeostasis in neuron and network function},
journal = {Nature Reviews Neuroscience},
volume =  {7},
pages = {563--574},
year = {2006}
}

@article{ruyter+bialek_1995,
author = {R de Ruyter van Steveninck and W Bialek}, 
title = {Reliability and statistical efficiency of a blowfly movement--sensitive neuron},
journal =  {Philosophical Transactions of the Royal Society of London},
volume = {348},
pages = {321--340},
year = {1995}
}

@incollection{bialek_1990,
author = {W Bialek}, 
title = {Theoretical physics meets experimental neurobiology},
booktitle = {1989 Lectures in Complex Systems. SFI Studies in the Sciences of Complexity, Lect. Vol. II},
editor = {E Jen}, 
pages = {513--595},
publisher = {Addison--Wesley},
address = {Menlo Park CA}, 
year = {1990}
}

@phdthesis{simoncelli_1993, 
author = {E P Simoncelli}, 
title = {Distributed Analysis and Representation of Visual Motion},
school =   {Massachusetts Institute of Technology}, 
year = {1993}
}

@article{weiss+al_2002,
author = {Y Weiss and E P Simoncelli and E H Adelson}, 
title = {Motion illusions as optimal percepts},
journal = {Nature Neuroscience},
volume = {5},
pages = {598--604},
year =  {2002}
}

@article{stocker+simoncelli_2006,
author = {A A Stocker and E P Simoncelli}, 
title = {Noise characteristics and prior expectations in human visual speed perception},  journal = {Nature Neuroscience},
volume = {9},
pages = {578--585},
year = {2006}
}

@article{zhang+stocker_2022, 
author = {L--Q Zhang and A A Stocker},
title = {Prior expectations in visual speed perception predict encoding characteristics of neurons in area {MT}},
journal =  {Journal of Neuroscience},
volume = {42},
issue = {14},
pages = {2951--2962},
year = {2022}
}

@book{knill+richards_2011,
editor = {D C Knill and W Richards}, 
title = {Perception as Bayesian Inference},
publisher = {Cambridge University Press}, 
address = {Cambridge UK},
year = {1996}
}

@article{mao+stocker_2024,
author = {J Mao and A A Stocker},  
title = {Sensory perception is a holistic inference process},
 journal = {Psychological Review},
 volume =  {131},
 pages = {858--890},
 year = {2024}
 }

@article{sinha+al_2021,
author = {S R Sinha and W Bialek and R R de Ruyter van Steveninck}, 
title = {Optimal local estimates of visual motion in a natural environment},
journal = {Physical Review Letters},
volume = {126},
pages = {018101},
year = {2021}
}

@article{siebert_1965,
journal = {Kybernetik},
year = {1965},
volume = {2},
pages = {206--215},
title =   {Some implications of the stochastic behavior of primary auditory neurons},
author = {W M Siebert}
}

@article{siebert_1970,
author = {W M Siebert}, 
title = {Frequency discrimination in the auditory system: Place or periodicity mechanisms?},
journal = {Proceedings of the IEEE},  
volume = {58}, 
pages = {723--730}, 
year = {1970}
}

@article{goldstein_1973,
title = {An optimum processor theory for the central formation of the pitch of complex tones},
author = {J L Goldstein},
journal = {Journal of the Acoustical Society of America},
volume = {54}, 
pages = {1496--1516},
year = {1973}
}

@article{palmer+al_2015,
title = {Predictive information in a sensory population},
author = {S E Palmer and O Marre and M J Berry{~II} and W Bialek},
journal = {Proceedings of the National Academy of Sciences (USA)},
volume = {112}, 
pages = {6908--6913},
year = {2015}
}

@article{abbe+zheng_2012,
  author={E A Abbe and L Zheng},
  title={A coordinate system for {G}aussian networks},
  journal={IEEE Transactions on Information Theory},
  volume={58},
  pages={721--733},
  year={2012},
  doi={10.1109/TIT.2011.2169536}
}

@article{Arikawa+al_2003,
  author={K Arikawa and S Mizuno and M Kinoshita and D G Stavenga},
  title={{Coexpression of two visual pigments in a photoreceptor causes an abnormally broad spectral sensitivity in the eye of the butterfly {\it {P}apilio xuthus}}},
  journal={Journal of Neuroscience},
  volume={23},
  pages={4527--4532},
  year={2003},
  doi={10.1523/JNEUROSCI.23-11-04527.2003}
}

@article{Belusic+al_2021,
  author={G Belu\v{s}i\v{c} and M Ili\'c and A Megli\v{c} and P Pirih},
  title={{Red--green opponency in the long visual fibre photoreceptors of brushfoot butterflies {\em ({N}ymphalidae)}}},
  journal={Proceedings of the Royal Society B},
  volume={288},
  pages={20211560},
  year={2021},
  doi={10.1098/rspb.2021.1560}
}

@article{briscoe+chittka_2001,
  author={A D Briscoe and L Chittka},
  title={The evolution of color vision in insects},
  journal={Annual Review of Entomology}, 
  volume={46},
  pages={471--510},
  year={2001},
  doi={10.1146/annurev.ento.46.1.471}
}

@article{Chittka+Menzel_1992,
author = {Lars Chittka and Randolf Menzel},
title = {The evolutionary adaptation of flower colours and the insect pollinators' colour vision},
journal = {Journal of Comparative Physiology A},
volume = {171},
pages = {171--181},
year = {1992}
}

@article{Barlow_1982,
author = {Horace B Barlow},
title = {What causes trichromacy? {A} theoretical analysis using comb--filtered spectra},
journal = {Vision Research},
volume = {22},
pages = {635--643},
year = {1982}
}

@article{clark+al_2017,
  author={R C Clark and R D Santer and J S Brebner},
  title={A generalized equation for the calculation of receptor noise limited colour distances in {\em n}--chromatic visual systems},
  journal={Royal Society Open Science},
  volume={4},
  pages={170712},
  year={2017},
  doi={10.1098/rsos.170712}
}

@article{dang+al_2025,
  author={A Dang and U Cerkvenik and M Ili\'c and P Pirih and E Debevc and A D Briscoe and G Belu\v{s}i\v{c}},
  title={Graded opsin co--expression along the butterfly retina fine tunes the spectral sensitivity of a colour--opponent cell across the visual field},
  journal={Journal of Comparative Physiology A},
  volume={212},
  pages={245--258},
  year={2026},
  doi={10.1007/s00359-025-01761-6}
}

@article{kitamoto+al_1998,
  author={J Kitamoto and K Sakamoto and K Ozaki and Y Mishina and K Arikawa},
  title={{Two visual pigments in a single photoreceptor cell: Identification and histological localization of three {mRNAs} encoding visual pigment opsins in the retina of the butterfly {\it {P}apilio xuthus}}},
  journal={Journal of Experimental Biology},
  volume={201},
  pages={1255--1261},
  year={1998},
  doi={10.1242/jeb.201.9.1255}
}

@article{Wernet+al_2006,
author = {Mathias F. Wernet and  Esteban O. Mazzoni and Arzu \c{C}elik and  Dianne M. Duncan and Ian Duncan and Claude Desplan},
title = {Stochastic {\em spineless} expression creates the retinal mosaic for colour vision},
journal = {Nature},
volume = {440},
pages = {174--180},
year = {2006}
}

@article{Mazzoni+al_2008,
  author={E O Mazzoni and A Celik and M F Wernet and D Vasiliauskas and R J Johnston and T A Cook and F Pichaud and C Desplan},
  title= {{ {\it Iroquois Complex} genes induce co--expression of {\it rhodopsins} in {\it Drosophila}}},
  journal={PLoS Biology},
  volume={6},
  pages={e97},
  year={2008},
  doi={10.1371/journal.pbio.0060097}
}

@article{mcculloch+al_2016,
  author={K J McCulloch and D Osorio and A D Briscoe},
  title={{Sexual dimorphism in the compound eye of {\it Heliconius erato}: A {\it Nymphalid} butterfly with at least five spectral classes of photoreceptor}},
  journal={Journal of Experimental Biology},
  volume={219},
  pages={2377--2387},
  year={2016},
  doi={10.1242/jeb.136523}
}

@article{mcculloch+al_2017,
  author={K J McCulloch and F Yuan and Y Zhen and M L Aardema and G Smith and J Llorente--Bousquets and P Andolfatto and A D Briscoe},
  title={Sexual dimorphism and retinal mosaic diversification following the evolution of a violet receptor in butterflies},
  journal={Molecular Biology and Evolution},
  volume={34},
  pages={2271--2284},
  year={2017},
  doi={10.1093/molbev/msx163}
}

@article{mcculloch+al_2022,
  author={K J McCulloch and A Macias--Muñoz and A Mortazavi and A D Briscoe},
  title={{Multiple mechanisms of photoreceptor spectral tuning in {\it Heliconius} butterflies}},
  journal={Molecular Biology and Evolution},
  volume={39},
  pages={msac067},
  year={2022},
  doi={10.1093/molbev/msac067}
}

@article{Osorio+Vorobyev_2005,
  author={D Osorio and M Vorobyev},
  title={Photoreceptor spectral sensitivities in terrestrial animals: Adaptations for luminance and colour vision},
  journal={Proceedings of the Royal Society B},
  volume={272},
  pages={1745--1752},
  year={2005},
  doi={10.1098/rspb.2005.3156}
}

@article{parker+maynardsmith_1990,
  author={G A Parker and J {Maynard Smith}},
  title={Optimality theory in evolutionary biology},
  journal={Nature},
  volume={348},
  pages={27--33},
  year={1990},
  doi={10.1038/348027a0}
}

@article{Perry+al_2016,
  author={M Perry and M Kinoshita and G Saldi and L Huo and K Arikawa and C Desplan},
  title={Molecular logic behind the three--way stochastic choices that expand butterfly colour vision},
  journal={Nature},
  volume={535},
  pages={280--284},
  year={2016},
  doi={10.1038/nature18616}
}

@article{Pirih+al_2022,
  author={P Pirih and M Ili\'c and A Megli\v{c} and G Belu\v{s}i\v{c}},
  title={{Opponent processing in the retinal mosaic of {\it Nymphalid} butterflies}},
  journal={Philosophical Transactions of the Royal Society B},
  volume={377},
  pages={20210275},
  year={2022},
  doi={10.1098/rstb.2021.0275}
}

@article{vanderkooi+al_2021,
  author={C J {van der Kooi} and D G Stavenga and K Arikawa and G Belu\v{s}i\v{c} and A Kelber},
  title={Evolution of insect color vision: From spectral sensitivity to visual ecology},
  journal={Annual Review of Entomology},
  volume={66},
  pages={435--461},
  year={2021},
  doi={10.1146/annurev-ento-061720-071644}
}

@article{vorobyev+osorio_1998,
  author={M Vorobyev and D Osorio},
  title={Receptor noise as a determinant of colour thresholds},
  journal={Proceedings of the Royal Society of London B},
  volume={265},
  pages={351--358},
  year={1998},
  doi={10.1098/rspb.1998.0302}
}

@book{Cronin+al_2014,
title = {Visual Ecology},
author = {Thomas W. Cronin and S\"onke Johnsen and  Justin Marshall and Eric J. Warrant},
publisher = {Princeton University Press},
address = {Princeton NJ},
year = {2014}
}

@article{lind+al_2017,
  author={O Lind and M J Henze and A Kelber and D Osorio},
  title={Coevolution of coloration and colour vision?},
  journal={Philosophical Transactions of the Royal Society B},
  volume={372},
  pages={20160338},
  year={2017},
  doi={10.1098/rstb.2016.0338}
}

@book{Cover+Thomas_1991,
  title={Elements of Information Theory},
  author={Cover, T.~M. and Thomas, J.~A.},
  year={1991},
  publisher={Wiley and Sons},
   address={New York}
}

@article{briscoe2005eyeshine,
  title={{Eyeshine and spectral tuning of long wavelength-sensitive rhodopsins: No evidence for red-sensitive photoreceptors among five {\it Nymphalini} butterfly species}},
  author={Briscoe, Adriana D and Bernard, Gary D},
  journal={Journal of Experimental Biology},
  volume={208},
  pages={687--696},
  year={2005},
  publisher={Company of Biologists}
}

@article{briscoe2010positive,
  title={{Positive selection of a duplicated UV-sensitive visual pigment coincides with wing pigment evolution in {\it Heliconius} butterflies}},
  author={Briscoe, Adriana D and Bybee, Seth M and Bernard, Gary D and Yuan, Furong and Sison-Mangus, Marilou P and Reed, Robert D and Warren, Andrew D and Llorente-Bousquets, Jorge and Chiao, Chuan-Chin},
  journal={Proceedings of the National Academy of Sciences (USA)},
  volume={107},
  number={8},
  pages={3628--3633},
  year={2010},
  publisher={National Academy of Sciences}
}

@article{lienard2021evolution,
  title={The evolution of red color vision is linked to coordinated rhodopsin tuning in lycaenid butterflies},
  author={Li{\'e}nard, Marjorie A and Bernard, Gary D and Allen, Andrew and Lassance, Jean-Marc and Song, Siliang and Childers, Richard Rabideau and Yu, Nanfang and Ye, Dajia and Stephenson, Adriana and Valencia-Montoya, Wendy A and others},
  journal={Proceedings of the National Academy of Sciences (USA)},
  volume={118},
  number={6},
  pages={e2008986118},
  year={2021},
  publisher={National Academy of Sciences}
}

\end{document}